\documentclass[aps,twocolumn,superscriptaddress,floatfix,nofootinbib]{revtex4-1}
\usepackage{amsmath,amssymb}
\usepackage{xcolor}

\usepackage[colorlinks]{hyperref}
\hypersetup{
    colorlinks = true,
    linkcolor=blue,
    citecolor=magenta,
    linktocpage}
    
\newcommand{\bea}{\begin{eqnarray}}
\newcommand{\eea}{\end{eqnarray}}
\newcommand{\cH}{\mathcal{H}}
\newcommand{\cN}{\mathcal{N}}
\newcommand{\cZ}{\mathcal{Z}}
\newcommand{\cA}{\mathcal{A}}

\newcommand{\rhoh}{\hat\rho}
\newcommand{\Dz}{\mathrm{D0}}
\newcommand{\no}{\nonumber}

\begin{document}

\begin{flushright}
\small KYUSHU-HET-393

\end{flushright}

\title{Haagerup Symmetry in String Theory}

\author{Justin Kaidi}
\affiliation{Department of Physics, Kyushu University, Fukuoka 819-0395, Japan}
\affiliation{Institute for Advanced Study, Kyushu University, Fukuoka 819-0395, Japan}
\affiliation{Quantum and Spacetime Research Institute (QuaSR), Kyushu University, Fukuoka 819-0395, Japan}

\begin{abstract}
We show that the worldsheet theory of Type II strings on $T^6$, at the point of enhanced $E_6$ symmetry, has topological lines obeying the Haagerup fusion rules. The massless states invariant under the left-moving lines are those of $\cN=5$ supergravity. Fusing the non-invertible line with the D0-brane gives an exact ${1 \over 8}$-BPS boundary state, which we call the Haagerup brane. It has mass $(3+\sqrt{13})/2$ times that of the D0-brane, the charges of a D4-brane bound to three D0-branes, and quartic invariant $I_4 = 27$. Its massless open strings form one vector multiplet and twelve chiral multiplets, only six of which follow from translations.
\end{abstract}

\maketitle

\section{Introduction}
Symmetries of a two-dimensional conformal field theory are implemented by topological lines, and it has proven fruitful to regard any topological line as a symmetry, whether or not it has an inverse \cite{Petkova:2000ip,Fuchs:2002cm,Frohlich:2006ch,Chang:2018iay,Bhardwaj:2017xup,Shao:2023gho,Kaidi:2026urc}. Such lines form a fusion category, which need not be a group. The Haagerup fusion category $\cH_3$, which first appeared in the theory of operator algebras \cite{haagerup1994principal,asaeda1999exotic,Izumi:2001mi}, is the simplest one that is not known to arise from finite groups or affine Lie algebras. Its simple lines are $1$, $\alpha$, $\alpha^2$, $\rho$, $\alpha\rho$, and $\alpha^2\rho$, with fusion rules \cite{grossman2012quantum}
\bea
\label{eq:fusion}
\alpha^3 &=& 1~, \hspace{0.2 in} \rho\, \alpha = \alpha^2 \rho~, 
\no \\
\rho^2 &=& 1 + \rho + \alpha \rho + \alpha^2 \rho~.
\eea
The line $\alpha$ generates a $\mathbb{Z}_3$ symmetry, while $\rho$ has no inverse, and its quantum dimension is $d_\rho = (3+\sqrt{13})/2$. Evidence that conformal field theories with these lines exist came first from lattice models \cite{Huang:2021nvb,Vanhove:2021zop}. A realization in the $(E_8)_1$ theory, anticipated in \cite{Evans:2010yr,Moller:2024xtt}, was proposed in \cite{Albert:2025umy}, and has since been established by explicit constructions of chiral algebras \cite{Huang:2026lqf,riesen2026haagerup,jiao2026explicit,arhancet2026haagerup,dong2026haagerup}.

It is natural to ask whether such an exotic symmetry can occur in string theory. Non-invertible lines on the worldsheet give selection rules for tree-level string amplitudes, which are in general violated by loops \cite{Heckman:2024obe,Kaidi:2024wio}, and the Haagerup category was considered in \cite{Heckman:2024obe} as a hypothetical example, with a concrete realization left as an open question. In one case the answer is immediate. The $E_8 \times E_8$ heterotic string \cite{Gross:1984dd} has two copies of $(E_8)_1$ among its left-movers, whose Haagerup lines commute with the stress tensor, and hence with the BRST charge. They have little to act on, however---the heterotic string has no D-branes, and on the sphere the correlation functions of $(E_8)_1$ are already fixed by its current algebra.

Type II strings are more interesting. The lines must preserve the worldsheet supersymmetry, and they act on D-branes by fusion with boundary states, so that a line can make new branes out of old ones. For torus compactifications, known non-invertible lines implement rational $O(d,d)$ rotations \cite{Bachas:2012bj}, and for K3 sigma models the lines preserving the superconformal algebra induce endomorphisms of the lattice of D-brane charges \cite{Angius:2024evd}; see also \cite{Cordova:2023qei}.

In this letter we show that Type II string theory on $T^6$, at the point in moduli space where the torus is the maximal torus of $E_6$, has worldsheet lines with the fusion rules (\ref{eq:fusion}) that preserve the worldsheet supersymmetry. These lines have three interesting features which we discuss. First, the massless closed-string states invariant under the lines that act on the left-movers are those of $\cN=5$ supergravity. Second, the line $\rho$ acts on the thirty-two Ramond-Ramond charges by an integer matrix that is not a U-duality. And third, it maps the D0-brane to a new ${1 \over 8}$-BPS brane, the Haagerup brane, whose mass is $d_\rho$ times that of the D0-brane, and whose charges are those of a D4-brane wrapped on a holomorphic four-cycle and bound to three D0-branes. These charges have quartic invariant $I_4 = 27$, as for a black hole with a horizon of finite area, and yet the brane is an exact conformal field theory. Its worldvolume theory has twelve massless chiral multiplets, of which translations of the torus and of its dual account for only six.

\section{The Haagerup algebra in sixteen fermions}

A superstring needs worldsheet fermions, while the chiral algebras of \cite{Huang:2026lqf,riesen2026haagerup,jiao2026explicit} are bosonic subalgebras of the $E_8$ lattice theory. We therefore turn to the fermionic cousin of $(E_8)_1$. Let $F$ be the theory of sixteen free Majorana-Weyl fermions in the Neveu-Schwarz sector, with $c=8$. It is related to $(E_8)_1$ by bosonization. Both are extensions of $\mathfrak{so}(16)_1$, by its vector representation in the case of $F$ and by a spinor representation in the case of $(E_8)_1$. The two known bosonic Haagerup algebras, that of \cite{Huang:2026lqf,riesen2026haagerup} and that of \cite{jiao2026explicit}, share a subalgebra $C$, of which each is an extension by a simple current \cite{dong2026haagerup}. The algebra $C$ has one more simple current, with half-integer weights starting at ${3 / 2}$. Extending $C$ by it gives a chiral algebra $V$ that is a subalgebra of $F$ instead of $(E_8)_1$, which we call the fermionic Haagerup algebra. Its sixteen fields of weight ${3 / 2}$ are cubic in the fermions. Its Neveu-Schwarz modules are labelled by the twelve simple objects of the Drinfeld center $\cZ(\cH_3)$ \cite{Evans:2010yr,Grossman:2015dza,Bottini:2025hri}, which we denote by $0$, $\pi_1$, $\pi_2$, $\sigma_{1,2,3}$, and $\mu_{1,\dots,6}$, of quantum dimensions $1$, $3d_\rho+1$, $3d_\rho+2$, $3d_\rho+2$, and $3d_\rho$, and
\bea
\label{eq:decomp}
F = V \oplus M_{\pi_1} \oplus \left( M_{\pi_2} \otimes \mathbb{C}^2 \right)~.
\eea
The topological lines of $F$ that commute with $V$ obey (\ref{eq:fusion}). They form the category $\cH_3$ or its close relative $\cH_2$, which has the same fusion rules \cite{grossman2012quantum,arhancet2026haagerupb}.\footnote{Note that $\pi_2$ denotes the module that appears twice in (\ref{eq:decomp}). In the labelling of \cite{Albert:2025umy} it is $\pi_2$ if the lines form $\cH_3$ and $\sigma_1$ if they form $\cH_2$. These two modules have the same character, and the modular matrices are invariant under their exchange, so that the results below hold in either case. } The three summands of (\ref{eq:decomp}) carry the three irreducible representations of the fusion algebra. In particular, $\alpha$ acts on $\mathbb{C}^2$ as $\mathrm{diag}(\omega, \bar\omega)$ with $\omega = e^{2\pi i/3}$, and trivially on $V$ and $M_{\pi_1}$, while
\bea
\label{eq:rhohat}
&&\rhoh\,\big|_{V} = d_\rho~, \hspace{0.4 in} \rhoh\,\big|_{M_{\pi_1}} = - d_\rho^{-1}~, \no \\
&&\hspace{0.2 in}\rhoh\,\big|_{M_{\pi_2} \otimes \mathbb{C}^2} = 1 \otimes \left( \begin{array}{cc} 0 & \nu \\ \bar\nu & 0 \end{array} \right)~.
\eea
Here $\nu$ is a phase, which depends on the basis of $\mathbb{C}^2$ and is determined below. Note that $\rho$ acts on a field as on the vacuum, i.e. by $d_\rho$, only if the field belongs to $V$.

What makes $V$ useful for string theory is that it contains an $\cN=2$ superconformal algebra. Write the fermions as two complex fermions $\psi_{1,2}$ and six complex fermions $\chi_i$. The $U(1)$ current is
\bea
\label{eq:Jcurrent}
J = \psi_1 \bar\psi_1 + \psi_2 \bar\psi_2 + {1 \over 3} \sum_{i=1}^6 \chi_i \bar\chi_i~,
\eea
with normal ordering understood, so that $\psi_{1,2}$ have charge $1$ and $\chi_i$ charge ${1 / 3}$, and the supercurrent is
\bea
\label{eq:Gplus}
G^+ &=& \psi_1 \left( \bar\chi\, m_1 \chi \right) + \psi_2 \left( \bar\chi\, m_2 \chi \right) \no \\
&& \hspace{0.2 in}+\, \sqrt{2 \over 3} \left( \chi_1 \chi_2 \chi_3 + \chi_4 \chi_5 \chi_6 \right)~.
\eea
The $\chi_i$ have been chosen to diagonalize $m_{1,2}$, such that on the first three $\chi_i$ they are $m_1 = x_1 \Lambda$ and $m_2 = y_1 \bar\Lambda$, and on the last three $m_1 = x_2 \Lambda$ and $m_2 = y_2 \bar\Lambda$, with $\Lambda = \mathrm{diag}(1, \omega, \omega^2)$. With $G^-$ the conjugate of $G^+$, Wick's theorem gives
\bea
\label{eq:GGope}
G^+(z)\, G^-(0) \sim {16/3 \over z^3} + {2 J(0) \over z^2} + {2 T(0) + \partial J(0) \over z}~,\,\,
\eea
with $T$ the stress tensor of all sixteen fermions, if and only if the matrix
\bea
\label{eq:unitary}
U = \sqrt{3 \over 2} \left( \begin{array}{cc} x_1 & x_2 \\ \bar y_1 & \bar y_2 \end{array} \right)
\eea
is unitary. The phases of $\psi_{1,2}$ multiply the rows of $U$, and up to these the solutions form a two-sphere,
\bea
\label{eq:family}
(x_1, x_2) &=& \sqrt{2 \over 3} \left( \cos\theta\, e^{i \phi}, \sin\theta \right)~, \no \\
(y_1, y_2) &=& \sqrt{2 \over 3} \left( - \sin\theta\, e^{- i \phi}, \cos\theta \right)~.
\eea
This two-sphere has a simple meaning. Sixteen is the dimension of $\mathfrak{su}(3) \oplus \mathfrak{su}(3)$, and the fermions can be labelled by its generators---the four real components of $\psi_{1,2}$ by the Cartan subalgebra, and the two triples of $\chi_i$ by the root vectors of the two factors. Fermions in the adjoint representation of a Lie algebra always have an $\cN=1$ supercurrent, cubic in the fermions with the structure constants as coefficients, and $G^+ + G^-$ is this supercurrent. Splitting it into $G^+$ and $G^-$ requires pairing the four real fermions of the Cartan subalgebra into the two complex fermions $\psi_{1,2}$, and the two-sphere is the set of such pairings, i.e. of complex structures on the Cartan subalgebra. At $\theta = 0$ the two factors decouple. The $\cN=2$ algebra contained in $V$ mixes them, and sits at
\bea
\label{eq:tilt}
\cos 2\theta = {1 \over \sqrt{13}}~, \hspace{0.4 in} e^{3 i \phi} = - i~,
\eea
as we show in Appendix \ref{sec:supercurrents}. This angle is how $\sqrt{13}$ enters the geometry of the torus.

The characters of the modules of $V$ are needed below. Those of $V \oplus M_{\pi_1}$, of $M_{\pi_2}$, and of the $M_{\sigma_i}$ are those of free fermions. The others are fixed by modular covariance, using the modular matrices of $\cZ(\cH_3)$ \cite{Evans:2010yr}, and by the first few states of $V$. They have non-negative integer coefficients, and are given in Appendix \ref{sec:characters}.

\section{Type II strings at the $E_6$ point}

A supersymmetric compactification needs an $\cN=2$ algebra with $c=9$ and integer charges, while ours has $c=8$ and charges in multiples of ${1 / 3}$. The remedy is standard \cite{Gepner:1987qi}. Let $\mathcal{M}$ be the $\cN=2$ minimal model at level one, a compact boson with $c=1$. The product $F \otimes \mathcal{M}$ has an $\cN=2$ algebra with $c=9$ and a $\mathbb{Z}_3$ symmetry $e^{2\pi i J_0}$, with $J_0$ the total charge. Gauging it, i.e. projecting onto integer charge and adding the twisted sectors, which are obtained from the untwisted one by spectral flow \cite{Schwimmer:1986mf}, gives a familiar theory, namely the lattice theory of $\mathbb{Z}^3 \oplus E_6$, which describes three complex fermions $\psi_{1,2,3}$ and six bosons on the maximal torus of $E_6$.\footnote{Note that the $\mathbb{Z}_3$ that was gauged is not the one generated by $\alpha$.} The fermions $\psi_{1,2}$ are those of (\ref{eq:Jcurrent}), and their superpartners are the currents $\partial z_a = \bar\chi\, m_a^\dagger \chi$, which with their conjugates span the Cartan subalgebra of $\mathfrak{su}(3)_1 \oplus \mathfrak{su}(3)_1 \subset (E_6)_1$. Combined with an identical right-moving sector, this is the internal theory of Type II strings on $T^6$, with complex coordinates $z_{1,2,3}$, at the point of enhanced $E_6 \times E_6$ current algebra.

The lines of $F$ must be extended to the twisted sectors and to the Ramond sector. In Appendix \ref{sec:lift}, we show that this is possible using the description of the lines in terms of a lattice of rank six \cite{arhancet2026haagerupc}, and that the lines act on a state obtained by spectral flow as they do on the state before the flow. Since $G^\pm$ belong to $V$, the resulting lines, which act on the left-movers, commute with the worldsheet supersymmetry, the BRST charge, and the GSO projection, and so act on the physical states of the string. As for any non-invertible worldsheet symmetry, this is a statement about the theory at tree level \cite{Heckman:2024obe,Kaidi:2024wio}.

The four left-moving spacetime supersymmetries are generated by the spin fields $|s_1 s_2 s_3\rangle$ of $\psi_{1,2,3}$ with $s_1 s_2 s_3 = +$. The first of them, $|{+}{+}{+}\rangle$, is the spectral flow of the vacuum, and $\rho$ multiplies it by $d_\rho$. In the basis $|{+}{+}{+}\rangle$, $|{+}{-}{-}\rangle$, $|{-}{+}{-}\rangle$, $|{-}{-}{+}\rangle$, the line $\rho$ acts as
\bea
\label{eq:Dmatrix}
D = \left( \begin{array}{cccc} d_\rho & 0 & 0 & 0 \\ 0 & 0 & \nu & 0 \\ 0 & \bar\nu & 0 & 0 \\ 0 & 0 & 0 & - d_\rho^{-1} \end{array} \right)~,
\eea
while on the fermions it acts as
\bea
\label{eq:swap}
\rhoh\, \psi_1 = \bar\nu\, \psi_2~, \hspace{0.1 in} \rhoh\, \psi_2 = \nu\, \psi_1~, \hspace{0.1 in} \rhoh\, \psi_3 = - d_\rho^{-1}\, \psi_3~,\,\,\,
\eea
with the same action on the currents $\partial z_{1,2,3}$. The fields $\psi_1$ and $\psi_2$ belong to the two copies of $M_{\pi_2}$, on which $\alpha$ acts as $\omega$ and $\bar\omega$, and they define the basis of $\mathbb{C}^2$ in (\ref{eq:rhohat}), while $\psi_3$ belongs to $M_{\pi_1}$. In this basis we find
\bea
\label{eq:phase}
\nu = \omega^k\, {x_2 \over y_1}~, \hspace{0.4 in} k = 0, 1, 2~,
\eea
where the three values of $k$ correspond to $\rho$, $\alpha\rho$, and $\alpha^2 \rho$, as we will learn when we study D-branes below.

Only one of the four left-moving supersymmetries is thus invariant under the lines. This has an interesting consequence for the closed strings. Of the sixteen massless left-moving states, which form an $\cN=4$ vector multiplet in four dimensions, the invariant ones are the two helicities of the vector and one pair of gaugino helicities. Together with the sixteen right-moving states they give $4 \times 16 = 64$ states, which are those of pure $\cN=5$ supergravity. Its ten scalars are the dilaton, the axion, and eight Ramond-Ramond scalars. By (\ref{eq:swap}), none of the $36$ moduli of the metric and $B$-field is invariant, so any deformation of the torus breaks the lines. Fields on which a line acts as on the vacuum are closed under the operator product, and so the tree-level amplitudes of these states close among themselves. Thus the lines single out the truncation of $\cN=8$ to $\cN=5$ supergravity. The same multiplet is the spectrum of certain asymmetric orbifolds \cite{Dabholkar:1998kv}, but here nothing has been gauged. The right-movers carry a second copy of the lines, and invariance under both leaves $\cN=2$ supergravity coupled to the universal hypermultiplet.

The action (\ref{eq:swap}) on the torus can also be made explicit. The currents $\partial z_{1,2}$ and their conjugates generate the translations of a four-torus, the product of the maximal tori of the two $SU(3)$ factors. Let $\zeta_{1,2}$ be complex coordinates on these factors in which their lattices are hexagonal, generated by $1$ and $\omega$. With $\zeta = (\zeta_1, \zeta_2)$, the exchange (\ref{eq:swap}) reads
\bea
\label{eq:eisenstein}
\rhoh : \zeta \mapsto {u \over \sqrt{13}} \left( \begin{array}{cc} 2 \sqrt{-3} & 1 \\ 1 & 2 \sqrt{-3} \end{array} \right) \bar\zeta~,
\eea
where the phase $u$ is $\bar\nu\, x_2 / y_1$ times a sixth root of unity. This reflection is not a symmetry of the lattice, and unlike the lines of \cite{Bachas:2012bj} it is not even a rotation with rational entries. For the phases (\ref{eq:phase}), however, $\sqrt{13}\, \rhoh$ maps the lattice into itself, as will be described in Appendix \ref{sec:torus}.

\section{Action on D-brane charges}

A topological line can be moved onto a boundary of the worldsheet, where it fuses with the boundary condition into a new one. In this way the lines act on D-branes and their charges. Consider now the Ramond-Ramond charges of Type IIA D-branes on $T^6$, which form the lattice $\Lambda^{\mathrm{even}} \mathbb{Z}^6 \cong \mathbb{Z}^{32}$. They enter the supersymmetry algebra through the anticommutators of the left- and right-moving supercharges, so that a charge vector $q$ determines a complex $4 \times 4$ matrix of central charges $Z(q)$, given in Appendix \ref{sec:torus}, whose rows are labelled by the left-moving supercharges in the basis of (\ref{eq:Dmatrix}), and whose columns by the right-moving ones. In units of the mass of the D0-brane, $Z$ is the identity for the D0-brane, and the mass of a BPS brane is the largest singular value of $Z$. A line acting on the left-movers acts on the rows, so that $\rho$ defines a linear map $R_\rho$ on charges by
\bea
\label{eq:Raction}
Z(R_\rho\, q) = D\, Z(q)~.
\eea
The fusion of $\rho$ with a boundary state \cite{Cardy:1989ir} is again a boundary state  with integer charges, so that $R_\rho$ must be a matrix of integers. This is a strong test, since $D$ contains $\sqrt{13}$ and $\nu$, while $Z$ knows about the lattice of the torus. It is satisfied only at the complex structure (\ref{eq:tilt}) and its images under the symmetries of the lattice, and only for the phases (\ref{eq:phase}), which is how we determined $\nu$. The resulting matrices then satisfy
\bea
\label{eq:Rfusion}
R_\alpha^3 &=& 1~, \hspace{0.26 in} R_\rho R_\alpha = R_\alpha^2 R_\rho~, \no \\
R_\rho^2 &=& 1 + \left( 1 + R_\alpha + R_\alpha^2 \right) R_\rho~,
\eea
and have unit determinant. The matrix $R_\alpha$ preserves the Dirac pairing $\langle q, q' \rangle$, as a symmetry should. The matrix $R_\rho$ is self-adjoint,
\bea
\label{eq:selfadjoint}
\langle R_\rho\, q, q' \rangle = \langle q, R_\rho\, q' \rangle~,
\eea
as expected for a self-dual line, which can be moved from one end of an open string to the other. The pairing of two images is then $\langle q, R_\rho^2\, q' \rangle$. For example, $\langle \rho \cdot \Dz, \rho \cdot \mathrm{D6} \rangle = 3$ while $\langle \Dz, \mathrm{D6} \rangle = 1$. So although $R_\rho$ has an inverse over the integers, it does not preserve the pairing, and is therefore not a U-duality as one may have naively expected.

For later use, note that the U-duality group $E_{7(7)}(\mathbb{Z})$ preserves the pairing and the quartic invariant \cite{Kallosh:1996uy,Sen:2008sp}, which on Ramond-Ramond charges is
\bea
\label{eq:Ifour}
I_4 = {1 \over 3} \Big[ \sum_i \lambda_i^4 - 2 \sum_{i<j} \lambda_i^2 \lambda_j^2 + 8\, \mathrm{Re} \det Z \Big]~
\eea
in terms of the singular values $\lambda_i$ of $Z(q)$, normalized so that it is an integer. When $Z$ is Hermitian with eigenvalues $a_i$, this is ${1 / 3}$ times the product of $a_1 + a_2 + a_3 + a_4$, $a_1 + a_2 - a_3 - a_4$, $a_1 - a_2 + a_3 - a_4$, and $a_1 - a_2 - a_3 + a_4$. The invariant vanishes for the D0-brane and for every other ${1 \over 2}$-BPS brane. Charges with $I_4 > 0$ are those of ${1 \over 8}$-BPS black holes with a horizon of finite area, whose entropy is $\pi \sqrt{I_4}$ at large charge.

\section{The Haagerup brane}

Now consider fusing $\rho$ with the boundary state of the D0-brane, which gives a boundary state $|\rho \cdot \Dz\rangle = \rhoh\, |\Dz\rangle$ that we call the Haagerup brane.\footnote{Note that the line acting on the right-movers gives the same brane, since the D0-brane identifies the left- and right-movers.  Acting on both left- and right-movers gives $\rho^2 \cdot \Dz$, which is the D0-brane together with the three branes $\alpha^k \rho \cdot \Dz$.} By (\ref{eq:Raction}) its matrix of central charges is $D$, with eigenvalues $d_\rho$, $1$, $-1$, and $-d_\rho^{-1}$. Its mass is $d_\rho M_{\Dz}$, since $\rhoh$ acts as $d_\rho$ on the vacuum, and this equals the largest singular value of $D$, which is not degenerate. The brane is therefore BPS, and preserves four of the thirty-two supercharges. Since $d_\rho - d_\rho^{-1} = 3$ and $d_\rho + d_\rho^{-1} = \sqrt{13}$, its quartic invariant is
\bea
\label{eq:Ifourrho}
I_4(\rho \cdot \Dz) = {1 \over 3} \cdot 3 \cdot 3\, (\sqrt{13} + 2) (\sqrt{13} - 2) = 27~.\,\,
\eea
Since U-duality preserves $I_4$, the Haagerup brane is not U-dual to the D0-brane.

What kind of brane is this? Its charge vector, given in Appendix \ref{sec:branecharges}, consists of D4- and D2-brane charges. The D2-brane charges are those induced on a D4-brane by the $B$-field, and the gauge-invariant charges that enter $Z(q)$ are a D4-brane charge and a D0-brane charge $q_0 = {3 \over 4}$. The D4-brane charge is Poincar\'e dual to $-P$, where $P$ is an integral two-form on $T^6$, which in a suitable integral basis of one-forms is
\bea
\label{eq:Pcubed}
P = dx^1 \wedge dx^2 + dx^3 \wedge dx^4 + 9\, dx^5 \wedge dx^6~,
\eea
so that ${1 \over 6} \int P^3 = 9$. In the complex structure of the torus, $P$ is positive and of type $(1,1)$, which is the condition for it to be the class of a holomorphic four-cycle $S$. The minus sign means that the D4-brane wraps $S$ with the orientation opposite to the one defined by the complex structure, as is needed for a supersymmetric bound state with D0-branes rather than anti-D0-branes. The fractional D0-brane charge also has a familiar origin, namely such a D4-brane acquires $-\chi(S)/24 = -{9 / 4}$ units from the curvature of $S$ \cite{Minasian:1997mm}, where $\chi(S) = \int P^3$ is the Euler number. The Haagerup brane thus has the charges of a supersymmetric D4-brane wrapped on $S$ and bound to three D0-branes.  We do not know whether the Haagerup brane can actually be deformed into a geometric brane of this kind, though.

More generally, $m$ D0-branes and $n$ Haagerup branes preserve a common supercharge. Their matrix of central charges $m + n D$ is Hermitian, and (\ref{eq:Ifour}) gives
\bea
\label{eq:tower}
I_4 \left( (m + n \rho) \cdot \Dz \right) = 9 n^3 (4 m + 3 n)~,
\eea
which is $4\, q_0 \cdot {1 \over 6} \int (nP)^3$ for the D4-brane charge dual to $- n P$ and the D0-brane charge $q_0 = m + {3 n \over 4}$. These are charges of the D0-D4 black holes whose entropy was derived in \cite{Maldacena:1997de} from the string obtained by wrapping an M5-brane on the four-cycle. 

How many BPS states have these charges? U-duality orbits of charges are labelled by $I_4$ and some additional discrete invariants \cite{Sen:2008sp}. In Appendix \ref{sec:branecharges} we evaluate them, and show that the charges can be mapped by U-duality to charges of the Neveu-Schwarz sector, as required in \cite{Sen:2008sp}. The index of ${1 \over 8}$-BPS states, in the convention of \cite{Sen:2008sp}, is then
\bea
\label{eq:index}
d(q) = \hat c(27) + 3\, \hat c(3) = 11576~,
\eea
where $\hat c(n)$ are the Fourier coefficients of $- \vartheta_1^2\, \eta^{-6}$. The Haagerup brane is an exact conformal field theory description of one brane with these charges.

\section{Open strings}

Because the Haagerup brane is the image of the D0-brane under a line, its open strings can be found exactly. Those between $\Dz$ and $\rho \cdot \Dz$ are the open strings of the D0-brane with a line $\rho$ attached to one end, and span the $\rho$-twisted sector of the left-moving theory. Those from $\rho \cdot \Dz$ to itself span the sectors twisted by $\rho^2 = 1 + \rho + \alpha\rho + \alpha^2\rho$. For the $c=8$ factor the closed-string channel contains $d_\rho \chi_0 - d_\rho^{-1} \chi_{\pi_1}$ and $d_\rho^2 \chi_0 + d_\rho^{-2} \chi_{\pi_1} + 2 \chi_{\pi_2}$, respectively, and the modular transformation to the open-string channel \cite{Evans:2010yr} gives the annulus partition functions
\bea
\label{eq:annulus}
\cA_{\Dz,\, \rho \Dz} &=& \chi_{\pi_1} + \chi_{\pi_2} + \sum_{i=1}^3 \chi_{\sigma_i} + \sum_{i=1}^6 \chi_{\mu_i}~,  \\
\cA_{\rho \Dz,\, \rho \Dz} &=& \chi_0 + 4 \chi_{\pi_1} + 5 \chi_{\pi_2}+\, 3 \sum_{i=1}^3 \chi_{\sigma_i} + 3 \sum_{i=1}^6 \chi_{\mu_i}~.\no
\eea
All multiplicities are non-negative integers, and the vacuum appears once in the second line, so that the Haagerup brane is a single elementary brane. The weights of the modules $\mu_i$ lie in ${6 i^2 \over 13} + {1 \over 2} \mathbb{Z}$. The denominator thirteen cannot be cancelled by the other factors, so these modules contain no massless states. There is no tachyon---by the unitarity bound of the $\cN=2$ algebra, a state of weight below ${1 / 2}$ and integer $U(1)$ charge has charge zero, and is removed by the GSO projection.

The massless open strings form vector and chiral multiplets of the four supercharges preserved by both branes, by which we mean the reductions to the worldline of the multiplets of four-dimensional $\cN=1$ supersymmetry. They are counted in Appendix \ref{sec:massless}. The D0-brane has one vector multiplet and three chiral multiplets, its positions on $T^6$. Between the D0-brane and the Haagerup brane there are three chiral multiplets in each direction, in agreement with $\langle \Dz, \rho \cdot \Dz \rangle = 0$. The Haagerup brane itself has one vector multiplet and twelve chiral multiplets. Six of the twelve are moduli, as can be seen by the following argument. The worldsheet theory is invariant under translations of the torus and of the T-dual torus. A D0-brane is moved by the former and is invariant under the latter, but the Haagerup brane is moved by both, as we show in Appendix \ref{sec:massless}. This gives twelve real moduli, which fill six chiral multiplets. They are what the positions and the Wilson lines would be for a D4-brane wrapped on $S$. The other six chiral multiplets have no such explanation. It would be interesting to determine whether a superpotential lifts them, and to compare the resulting moduli space with the index (\ref{eq:index}). Finally, the line $\alpha$ can be gauged, possibly together with a shift, which leads to orbifolds of CHL type \cite{Chaudhuri:1995fk}, to be discussed elsewhere.

\section*{Acknowledgements}

The author is supported by JSPS KAKENHI Grant No. 26K17152 and through the Inamori Frontier Program at Kyushu University. 
The $\cN=2$ superconformal algebra (\ref{eq:GGope}) at the point (\ref{eq:tilt}), described in detail in Appendix \ref{sec:supercurrents}, was identified using ChatGPT (OpenAI) and Claude (Anthropic). 

\bibliography{haagerup_letter}

\appendix

\section{The supercurrents and the Haagerup point}
\label{sec:supercurrents}

We first derive the condition that the matrix $U$ of (\ref{eq:unitary}) be unitary, and then explain where the algebra $V$ and the angle (\ref{eq:tilt}) come from.

The fermions are normalized so that $\psi_a(z) \bar\psi_b(0) \sim \delta_{ab}/z$ and $\chi_i(z) \bar\chi_j(0) \sim \delta_{ij}/z$, and operator products are computed with Wick's theorem. Consider first $G^+ G^+$, which must be regular. Two terms of the form $\psi_a (\bar\chi\, m_a \chi)$ give $\mathrm{tr}(m_a m_b)\, \psi_a \psi_b / z^2$ when both pairs of $\chi$ are contracted, and $\psi_a \psi_b\, \bar\chi\, [m_a, m_b]\, \chi / z$ when one pair is. Such a term contracted with the cubic term gives $\psi_a$ times the cubic term with $m_a$ acting on each of its three fermions in turn, which for diagonal $m_a$ is the cubic term multiplied by the sum of the three corresponding eigenvalues. With $m_1$ and $m_2$ as in the main text, the two matrices commute, they are traceless on each triple because $1 + \omega + \omega^2 = 0$, and $\mathrm{tr}(m_1^2)$ and $\mathrm{tr}(m_2^2)$ vanish for the same reason. The one condition that remains is $\mathrm{tr}(m_1 m_2) = 3 (x_1 y_1 + x_2 y_2) = 0$. Consider next $G^+ G^-$. The coefficient of $\psi_a \bar\psi_b / z^2$ is $\mathrm{tr}(m_a m_b^\dagger)$, which must equal $2 \delta_{ab}$ to reproduce $2J$, so that $|x_1|^2 + |x_2|^2 = |y_1|^2 + |y_2|^2 = {2 \over 3}$. The cubic terms give the coefficient ${2 \over 3}$ of each $\chi_i \bar\chi_i / z^2$, which explains their normalization and the charge ${1 \over 3}$ of the $\chi_i$. The central term is then $2 + 2 + {4 \over 3} = {16 \over 3}$, as it must be for $c = 8$. At order $1/z$ there are terms quartic in the $\chi_i$, which are absent from $2T + \partial J$. They cancel if $|x_i|^2 + |y_i|^2 = {2 \over 3}$ for $i = 1, 2$ and $x_1 \bar x_2 + \bar y_1 y_2 = 0$. Together these conditions say that the rows and the columns of $U$ are orthonormal.

We now turn to the algebra $V$. The two bosonic Haagerup algebras are distinguished by the levels of their two $\mathfrak{su}(2)$ current algebras, which are $(1, 39)$ for that of \cite{Huang:2026lqf,riesen2026haagerup} and $(3, 13)$ for that of \cite{jiao2026explicit,arhancet2026haagerup}. They have a common subalgebra $C$, and among the modules of $C$ there are four simple currents \cite{dong2026haagerup}: $C$ itself, the modules $C_1$ and $C_2$ that extend it to the two bosonic algebras, and their fusion product $C_3$, whose weights are half-integers. The fermionic Haagerup algebra is $V = C \oplus C_3$. This is the pattern of the three simple currents of $\mathfrak{so}(16)_1$. Indeed, $C$ is contained in $\mathfrak{so}(16)_1$, and $C_1$, $C_2$, and $C_3$ lie in its three other sectors, namely the two spinors, which extend it to two copies of $(E_8)_1$, and the vector, which extends it to $F$.

\begin{table*}[t]
\begin{tabular}{c|c|l}
module & $h_0$ & $c_0, c_1, c_2, \dots$ \\ \hline
$0$ & $0$ & $1, 0, 2, 16, 64, 178, 468, 1240, 3026$ \\
$\pi_1$ & $0$ & $0, 4, 40, 176, 626, 1926, 5314, 13560, 32522$ \\
$\pi_2$, $\sigma_1$ & $0$ & $0, 6, 39, 192, 693, 2100, 5781, 14808, 35541$ \\
$\sigma_2$ & $1/3$ & $1, 24, 123, 456, 1452, 4176, 10950, 26688, 61692$ \\
$\sigma_3$ & $2/3$ & $15, 72, 294, 1008, 2991, 7992, 19908, 46944, 105366$ \\
$\mu_1$ & $6/13$ & $3, 30, 148, 520, 1596, 4480, 11518, 27664, 63180$ \\
$\mu_2$ & $9/26$ & $2, 22, 104, 385, 1252, 3581, 9304, 22667, 52468$ \\
$\mu_3$ & $2/13$ & $0, 10, 61, 240, 807, 2412, 6508, 16224, 38193$ \\
$\mu_4$ & $5/13$ & $3, 24, 113, 430, 1374, 3848, 9958, 24260, 55900$ \\
$\mu_5$ & $1/26$ & $0, 7, 40, 171, 624, 1908, 5200, 13182, 31518$ \\
$\mu_6$ & $3/26$ & $0, 6, 52, 223, 744, 2217, 6032, 15179, 35864$
\end{tabular}
\caption{Neveu-Schwarz characters of the modules of the fermionic Haagerup algebra, written as $q^{h_0 - 1/3} \sum_{n \geq 0} c_n\, q^{n/2}$.}
\label{tab:characters}
\end{table*}

To construct $G^+$ explicitly we use the ordered basis of simple roots of $E_6 \oplus A_2$, the generators $B_F$, $P_E$, $u_{2,6}$, and $u_{1,7}$, and the antilinear involution of Sections 4.3 and 4.4 of \cite{dong2026haagerup}, which is called $\theta_J$ there and which we denote by $\vartheta$ to avoid confusion with the angle $\theta$. Let $p$ and $p'$ be the momenta of the two Cartan currents of the algebra of levels $(3, 13)$, which satisfy $p^2 = 6$, $p'^2 = 26$, and $p \cdot p' = 0$; our $p'$ is called $b$ in \cite{dong2026haagerup}. The vector $s = (p + p')/4$ has $s^2 = 2$. The fields $e^{\pm i s \cdot \phi}$ belong to $C_1$, and their operator products with the fields of $C_2$ contain the fields of $C_3$ \cite{dong2026haagerup}. In this way one obtains three fields of weight ${3 / 2}$ and charge one under $J$,
\bea
\label{eq:intertwiners}
W_1 &=& (e^{s})_{-1/2}\, B_F~, \no \\
W_2 &=& (e^{s})_{1/2}\, (P_E)_0\, \vartheta\, u_{2,6}~, \no \\
W_3 &=& (e^{-s})_{1/2}\, (u_{2,6})_1\, (B_F)_0^5\, u_{1,7}~,
\eea
where $e^{\pm s}$ stands for $e^{\pm i s \cdot \phi}$, and $a_n$ acting on a field denotes the coefficient of $z^{-n-1}$ in its operator product with $a(z)$. The relative phases depend on the cocycle of the lattice, which we take to be $\epsilon(x, y) = \exp(i \pi\, x^T \Xi\, y)$, where the matrix $\Xi$ has diagonal entries one, equals the Gram matrix of the roots below the diagonal, and vanishes above it except for $\Xi_{25} = \Xi_{27} = 2$.\footnote{Note that this cocycle is the one for the lattice exponentials in (\ref{eq:intertwiners}) and (\ref{eq:latticeG}). Rewriting them in terms of the sixteen fermions requires in addition the signs that make different fermions anticommute, which change the coefficients of the supercurrent by phases.} Written out in exponentials $e^{i \lambda \cdot \phi}$, the fields $W_1$, $W_2$, and $W_3$ contain $7$, $14$, and $9$ terms with $\lambda^2 = 3$, of charges ${9 \over 2}$, ${1 \over 2}$, and $-{7 \over 2}$ under $p' \cdot \partial\phi$. The supercurrent is
\bea
\label{eq:latticeG}
G^+ = {1 \over \sqrt{39}} \left( 2\, W_1 + 3\, W_2 + {i \sqrt{3} \over 240}\, W_3 \right)~.
\eea
The three terms contribute ${4 \over 3}$, $2$, and $2$ to the coefficient ${16 \over 3}$ of the cubic pole in (\ref{eq:GGope}). The lower poles reproduce $2J$ and $2T + \partial J$, with $J = {2i \over 3}\, p \cdot \partial\phi$ and $T$ the stress tensor of the eight bosons, and $G^+ G^+$ is regular.

To compare with (\ref{eq:Gplus}), take as the eight complex fermions the exponentials $e^{i \lambda \cdot \phi}$ with $\lambda^2 = 1$ and positive charge under $J$. The two of charge one are $\psi_{1,2}$, with $\psi_1$ of momentum $(2, 7, 9, 5, 4, 3, 1, -1)/6$ in the basis of simple roots. The coefficients of $\psi_a \bar\chi_i \chi_j$ in $G^+$ define two commuting normal matrices $m_a$, and the matrix $H = m_1 m_1^\dagger$ is found to satisfy
\bea
\label{eq:anglepolynomial}
H^2 - {2 \over 3}\, H + {4 \over 39} = 0~, \hspace{0.3 in} \mathrm{tr}\, H = 2~.
\eea
Its eigenvalues are therefore ${1 \over 3} (1 \pm 1/\sqrt{13})$, each three times. On each eigenspace $m_1$ is traceless and $m_1^3$ is a multiple $a_\pm$ of the identity, with $a_+ \bar a_- = - 8i / (39 \sqrt{39})$. The eigenvalues of $m_1$ are thus $x_1 (1, \omega, \omega^2)$ and $x_2 (1, \omega, \omega^2)$, with $|x_1|^2 - |x_2|^2 = 2/(3 \sqrt{13})$ and $x_1^3\, \bar x_2^3$ negative imaginary. These are the two conditions in (\ref{eq:tilt}). The product $m_1 m_2$ is a multiple of the identity on each triple, with opposite values on the two, and the terms cubic in the $\chi_i$ are the two products in (\ref{eq:Gplus}), with coefficients of absolute value $\sqrt{2/3}$. A change of the phases of the fermions then gives (\ref{eq:Gplus}).

\section{Characters}
\label{sec:characters}

We now compute the characters of the fermionic Haagerup algebra. To do so, note that the line $\alpha$ multiplies six of the eight complex fermions of $F$ by $\omega$ or $\bar\omega$ and leaves two invariant, in a suitable basis. The traces of $1$ and of $\alpha$ over $F$ therefore give
\bea
\label{eq:freechar}
\chi_0 + \chi_{\pi_1} + 2 \chi_{\pi_2} &=& q^{-1/3} \prod_{n \geq 1} \left( 1 + q^{n - 1/2} \right)^{16}~, \no \\
\chi_0 + \chi_{\pi_1} - \chi_{\pi_2} &=& q^{-1/3} \prod_{n \geq 1} \left( 1 + q^{n - 1/2} \right)^{4} \no \\
&& \hspace{-0.2 in} \times \left( 1 - q^{n - 1/2} + q^{2n - 1} \right)^{6}~,
\eea
and the $\chi_{\sigma_i}$ are the three parts of the character of the $\alpha$-twisted sector with weights in ${1 \over 2} + {1 \over 2} \mathbb{Z}$, ${1 \over 3} + {1 \over 2} \mathbb{Z}$, and ${2 \over 3} + {1 \over 2} \mathbb{Z}$. The modular transformation $\tau \to -1/\tau$ acts by the modular matrix $\mathsf{S}$ of $\cZ(\cH_3)$ \cite{Evans:2010yr,Bottini:2025hri},
\bea
\label{eq:Srows}
3\, \mathsf{S} \chi_0 &=& {d_\rho^{-1} \chi_0 + d_\rho \chi_{\pi_1} + 3 \sum_{i=1}^6\chi_{\mu_i} \over \sqrt{13}} +\, \chi_{\pi_2} + \sum_{i=1}^3 \chi_{\sigma_i}~, \no \\
3\, \mathsf{S} \chi_{\pi_1} &=& {d_\rho \chi_0 + d_\rho^{-1} \chi_{\pi_1} - 3\sum_{i=1}^6\chi_{\mu_i} \over \sqrt{13}} +\, \chi_{\pi_2} + \sum_{i=1}^3 \chi_{\sigma_i}~, \no \\
3\, \mathsf{S} \chi_{\pi_2} &=& \chi_0 + \chi_{\pi_1} + 2 \chi_{\pi_2} - \sum_{i=1}^3 \chi_{\sigma_i}~.
\eea
The partition functions (\ref{eq:annulus}) follow from these three rows, with $d_\rho - d_\rho^{-1} = 3$ and $d_\rho + d_\rho^{-1} = \sqrt{13}$. For instance, $\mathsf{S}$ applied to $d_\rho \chi_0 - d_\rho^{-1} \chi_{\pi_1}$ gives $\chi_{\pi_1} + \chi_{\pi_2} +\sum_{i=1}^3 \chi_{\sigma_i}  + \sum_{i=1}^6\chi_{\mu_i} $.

The difference $\chi_- := \chi_0 - \chi_{\pi_1}$ and the $\chi_{\mu_i}$ are not free-fermion characters. They transform among themselves,
\bea
\label{eq:Sblock}
\sqrt{13}\, \mathsf{S} \chi_- &=& - \chi_- + 2 \sum_{i=1}^6 \chi_{\mu_i}~, \no \\
\sqrt{13}\, \mathsf{S} \chi_{\mu_i} &=& \chi_- - 2 \sum_{j=1}^6 \cos \left( {2 \pi \over 13}\, i j \right)\, \chi_{\mu_j}~,
\eea
with the weights of $M_{\mu_i}$ lying in ${6 i^2 \over 13} + {1 \over 2} \mathbb{Z}$. The same relations connect the sector with $(-1)^F$ inserted to the Ramond sector of the sixteen fermions, in which unitarity requires all weights to be at least ${1 / 3}$. These conditions leave four free parameters, which are the multiplicities of the vacuum and of states of weight ${2 \over 13}$, ${1 \over 26}$, and ${3 \over 26}$ in $M_{\mu_3}$, $M_{\mu_5}$, and $M_{\mu_6}$. The dimensions $1$, $0$, $2$, and $16$ of $V$ at weights $0$, ${1 \over 2}$, $1$, and ${3 \over 2}$ fix them, with the last three multiplicities vanishing. The final result is given in Table \ref{tab:characters}; for example,
\bea
\label{eq:chiV}
\chi_0 &=& q^{-1/3} \left( 1 + 2 q + 16 q^{3/2} + 64 q^2 \right. \no \\
&&\hspace{0.2 in} \left. +\, 178 q^{5/2} + 468 q^3 + \dots \right)~.
\eea
This predicts that $V$ has dimension $64$, $178$, and $468$ at weights $2$, ${5 \over 2}$, and $3$, and these are the dimensions of the spaces spanned by the modes of the sixteen fields of weight ${3 \over 2}$ and of the two currents acting on the vacuum of $F$. The vacuum coefficients through weight four can also be obtained from the decomposition of the bosonic algebra of levels $(3, 13)$ under its two $\mathfrak{su}(2)$ current algebras \cite{arhancet2026haagerup}. The states that are even under the involution lie in $C$, and shifting the momenta $\lambda$ of the odd states by $s$ gives the states of $C_3$, with weights changed by $1 + s \cdot \lambda$. The same decomposition gives the multiplicities $3$, $2$, $10$, $3$, $7$, and $6$ of the lowest states of the $M_{\mu_i}$ in the table.

\section{The lift to the string worldsheet}
\label{sec:lift}

The lines of the main text are defined on the sixteen fermions $F$. The left-moving theory of the string contains in addition the sectors obtained from $F \otimes \mathcal{M}$ by spectral flow with respect to the total $U(1)$ current, by integer amounts for the twisted sectors of the $\mathbb{Z}_3$ gauging and by half-integer amounts for the Ramond sector. That the lines commute with $J$ does not by itself tell us how they act on these sectors. The line $e^{i t J_0}$, for instance, commutes with $J$, and yet it multiplies the field that implements spectral flow by a phase. Here we show that the Haagerup lines extend to all of these sectors, in a way compatible with the operator products between them, and that $\rhoh$ acts on a flowed state as it does on the state before the flow. 

Let $e_1, \dots, e_8$ be an orthonormal basis in which $F$ is the theory of the lattice $\mathbb{Z}^8$, with $\psi_{1,2}$ carrying the momenta $e_{1,2}$, and in which the two Cartan currents of the algebra of levels $(3, 13)$ are $p \cdot \partial\phi$ and $p' \cdot \partial\phi$, with
\bea
\label{eq:pvectors}
p &=& {1 \over 2}\, (3, 3, 1, 1, 1, 1, 1, 1)~, \no \\
p' &=& {1 \over 2}\, (1, 1, -5, -5, 3, -5, 3, 3)~.
\eea
The vectors of $\mathbb{Z}^8$ orthogonal to $p$ and $p'$ form an even lattice $K$ of rank six and determinant $39$, whose roots form the system $A_2 \oplus A_2 \oplus A_1$. They are also the vectors of the $E_8$ lattice orthogonal to $p$ and $p'$, and $s = (p + p')/4$ belongs to neither lattice. Let $\Omega$ be the subalgebra of the bosonic algebra of levels $(3, 13)$ that commutes with its two Cartan currents. It is a subalgebra of the lattice theory of $K$, and the following facts are established in \cite{arhancet2026haagerupc}. First, the representations of $\Omega$ are labelled by pairs $(X, \kappa)$ of a simple object $X$ of $\cZ(\cH_3)$ and an abelian charge $\kappa$ in $K^*/K \cong \mathbb{Z}_{39}$. The sector of the lattice theory with momenta in $K + \kappa$ consists of representations $(X, \kappa)$ with this same $\kappa$, and with multiplicities that do not depend on $\kappa$, which are those of (\ref{eq:decomp}). The Haagerup lines act on the label $X$, as in (\ref{eq:rhohat}), and do not see $\kappa$. Finally, the bosonic Haagerup algebra consists of the representations $(0, \kappa)$ of $\Omega$, multiplied by exponentials with momenta along $p$ and $p'$. The same is true of the fermionic algebra $V$, because the fields $e^{\pm i s \cdot \phi}$ that generate it from the bosonic one have momentum orthogonal to $K$, and so do not change the label $X = 0$. This is the lattice version of the statement that the lines commute with $V$.

Now let $e_9$ be the unit vector of the boson of $\mathcal{M}$, whose lattice is generated by $\sqrt{3}\, e_9$. The lattice of the left-moving theory of the string is
\bea
\label{eq:stringlattice}
L = \left\{ x \in \mathbb{Z}^8 \oplus \mathbb{Z} \sqrt{3}\, e_9 \,\,|\,\, v \cdot x \in \mathbb{Z} \right\} + \mathbb{Z}\, v~,
\eea
where $v = {1 \over 3} (2p + \sqrt{3}\, e_9)$ is the shift of the momenta under one unit of spectral flow. The first term is the projection onto integer charge, and the second adds the twisted sectors. The lattice $L$ contains $K$. The vectors of $L$ orthogonal to $K$ form a lattice $K^\perp$ of rank three, generated by $b_1 = e_1 + e_2 + e_3 + e_4 + e_6$, $b_2 = 2 e_1 + 2 e_2 + e_5 + e_7 + e_8$, and $v$, with Gram matrix
\bea
\label{eq:Kperpgram}
\left( \begin{array}{ccc} 5 & 4 & 3 \\ 4 & 11 & 5 \\ 3 & 5 & 3 \end{array} \right)~,
\eea
of determinant $13$. The lattice $L$ is larger than the sum of $K$ and $K^\perp$, which it contains with index $13$. The other sectors are obtained by adding multiples of $e_1$, the momentum of $\psi_1$, whose component along $K^\perp$ is ${1 \over 13} (b_1 + 2 b_2)$. In other words, the left-moving theory of the string consists of thirteen sectors, in each of which a sector $K + \kappa$ of the lattice theory of $K$ is paired with a sector of three free bosons. By the facts quoted above, the label $X$ and the abelian charge $\kappa$ are independent. Indeed, the fields of $(X, \kappa)$ arise in the operator products of the fields of $(X, 0)$, which belong to the lattice theory of $K$, with those of the simple current $(0, \kappa)$, and these two kinds of fields are local with respect to each other. Consider first the fields of integer weight, whose momenta form the even sublattice of $L$. In the category of modules of the chosen chiral subalgebra, the extension algebra factors as the Haagerup algebra object times an abelian algebra made of simple currents and free bosons. The lattice gluing acts only in the abelian factor, so the lines and their junctions extend to the whole theory unchanged \cite{Fuchs:2002cm,Frohlich:2006ch}. The fields of half-integer weight are obtained by a shift of the momenta by $v$, the Ramond sector by a further shift by ${1 \over 2} v$, and the three classes of $L^*/L$ that are paired with the right-movers by shifts in the weight lattice of $E_6$. These shifts change only the abelian charges and the momenta along $K^\perp$, so that the GSO projection and the pairing with the right-movers are respected as well \cite{Runkel:2022fzi}. In particular the spin field $|{+}{+}{+}\rangle$ has internal momentum ${1 \over 2} v$, which lies entirely along $K^\perp$, so that it carries the label $X = 0$ of the vacuum and is multiplied by $d_\rho$, and the spin fields $|{+}{-}{-}\rangle$ and $|{-}{+}{-}\rangle$, with momenta $e_1 - {1 \over 2} v$ and $e_2 - {1 \over 2} v$, inherit the action of the lines on $\psi_1$ and $\psi_2$.

\section{The torus and the D-brane charges}
\label{sec:torus}

We next turn to a description of the torus and D-brane charges. In this section $e_3, \dots, e_8$ are the momenta of the fermions $\chi_1, \dots, \chi_6$ of (\ref{eq:Gplus}), which diagonalize $m_{1,2}$. This basis differs from that of (\ref{eq:pvectors}) by a unitary rotation of the $\chi_i$, which changes neither $p$ and $v$ nor the form (\ref{eq:stringlattice}) of the lattice. The lattice contains the orthogonal unit vectors $u_1 = e_1$, $u_2 = e_2$, and $u_3 = {1 \over 3}(e_3 + \dots + e_8 + \sqrt{3}\, e_9)$, which are the momenta of $\psi_{1,2,3}$, and the vectors orthogonal to them form the root lattice of $E_6$. A convenient set of simple roots is
\bea
\label{eq:simpleroots}
w_1 &=& e_4 - e_5~, \no \\
w_2 &=& e_8 - e_4~, \no \\
w_3 &=& e_3 + e_4 + e_5 - u_3~, \no \\
w_4 &=& u_3 - e_4 - e_5 - e_8~, \no \\
w_5 &=& u_3 - e_3 - e_6 - e_7~, \no \\
w_6 &=& e_7 - e_3~,
\eea
with Gram matrix
\bea
\label{eq:gram}
G = \left( \begin{array}{cccccc} 2 & -1 & 0 & 0 & 0 & 0 \\ -1 & 2 & -1 & 0 & 0 & 0 \\ 0 & -1 & 2 & -1 & 0 & -1 \\ 0 & 0 & -1 & 2 & -1 & 0 \\ 0 & 0 & 0 & -1 & 2 & 0 \\ 0 & 0 & -1 & 0 & 0 & 2 \end{array} \right)~.
\eea
The torus is $\mathbb{R}^6$ modulo the lattice generated by the vectors $2\pi \sqrt{\alpha'}\, w_i/\sqrt{2}$, and the $B$-field has components $B_{ij} = {1 \over 2} G_{ij}$ for $i < j$ in this basis. The left- and right-moving momenta of a state with momentum numbers $n$ and winding numbers $\tilde n$ are $k_{L,R} = E^{-T} \left( n + (B \pm {1 \over 2} G)\, \tilde n \right)$, with $E$ the matrix whose columns are the $w_i$, and both lie in the weight lattice of $E_6$.

The superpartners of $\psi_{1,2}$ are the currents $\partial z_{1,2}$ of the main text, which are linear in the currents $\partial\phi_i$ of the lattice. The superpartner of $\psi_3$ is instead proportional to the sum of three root vectors of $E_6$, with roots $e_3 + e_4 + e_5 - u_3$, $e_6 + e_7 + e_8 - u_3$, and $\sqrt{3}\, e_9 - u_3$, which come from the three cubic terms in the supercurrents of $F$ and $\mathcal{M}$. These three roots add up to zero. They generate a third $\mathfrak{su}(3)$, which commutes with the other two, and the sum of their root vectors is conjugate to an element of its Cartan subalgebra. After the corresponding $SU(3)$ rotation of the left-moving bosons, which is a symmetry of the lattice theory, the supercurrent takes the standard form $G^+ = \sum_a \psi_a\, \partial \bar z_a$ for a torus with complex coordinates $z_{1,2,3}$. On a vector $\sum_{i=3}^{9} t_i\, e_i$ of the lattice these coordinates take the values
\bea
\label{eq:zcoords}
z_1 &=& \bar x_1\, \bar\jmath_1 + \bar x_2\, \bar\jmath_2~, \no \\
z_2 &=& \bar y_1\, j_1 + \bar y_2\, j_2~, \no \\
z_3 &=& {h_1 - h_2 \over \sqrt{6}} +\, {i \over 3 \sqrt{2}} \left( h_1 + h_2 - 2 \sqrt{3}\, t_9 \right)~,
\eea
where $j_1 = t_3 + \omega t_4 + \bar\omega t_5$, $j_2 = t_6 + \omega t_7 + \bar\omega t_8$, $h_1 = t_3 + t_4 + t_5$, and $h_2 = t_6 + t_7 + t_8$. They are normalized so that $|z_1|^2 + |z_2|^2 + |z_3|^2$ is the length squared of the vector. The phase of $z_3$ is a convention, which does not affect anything below. The roots with $z_3 = 0$ form the system $A_2 \oplus A_2$ of the four-torus of the main text, whose coordinates $\zeta_{1,2}$ are proportional to $j_{1,2}$. They have $|z_1|^2 : |z_2|^2 = (1 \pm 1/\sqrt{13}) : (1 \mp 1/\sqrt{13})$, which is what the condition $\cos 2\theta = 1/\sqrt{13}$ means for the torus. The line $\alpha$ acts on $(z_1, z_2, z_3)$ as $\mathrm{diag}(\omega, \bar\omega, 1)$, which is a rotation in the Weyl group of $E_6$. In a basis of two simple roots for each factor of $A_2 \oplus A_2$, the action (\ref{eq:eisenstein}) of $\sqrt{13}\, \rhoh$ on the lattice of the four-torus is the integer matrix
\bea
\label{eq:Nmatrix}
\sqrt{13}\, \rhoh = \left( \begin{array}{cccc} 4 & -2 & 1 & -1 \\ 2 & -4 & 1 & 0 \\ 0 & 1 & 2 & 2 \\ -1 & 1 & 4 & -2 \end{array} \right)~,
\eea
which squares to $13$.

A charge vector assigns an integer $q_A$ to each subset $A$ of $\{1, \dots, 6\}$ of even size, which give the number of D-branes wrapped on the cycle spanned by the $w_i$ with $i$ in $A$. Its central charges involve only the zero modes of the fermions. In the Ramond sector the zero modes of $\psi_a$ and $\bar\psi_a$ raise and lower the sign $s_a$ of the states $|s_1 s_2 s_3\rangle$, and obey $\{\psi_a, \bar\psi_b\} = \delta_{ab}$. The zero mode of the fermion in the direction of a lattice vector $w$ is then the gamma matrix
\bea
\label{eq:gammas}
\gamma(w) = {1 \over \sqrt{2}} \sum_{a=1}^3 \left( \bar z_a(w)\, \psi_a + z_a(w)\, \bar\psi_a \right)~,
\eea
with $z_a(w)$ as in (\ref{eq:zcoords}), and the matrices $\gamma_i = \gamma(w_i)$ obey $\gamma_i \gamma_j + \gamma_j \gamma_i = G_{ij}$. The D0-brane has $Z = 1$, and a D-brane wrapped on the cycle spanned by $w_{i_1}, \dots, w_{i_p}$, with $i_1 < \dots < i_p$, has
\bea
\label{eq:centralcharge}
Z = \gamma_{i_p} \cdots \gamma_{i_1}~,
\eea
restricted to the four states with $s_1 s_2 s_3 = +$. The matrix $Z(q)$ of a general charge vector is the sum of these matrices with the coefficients $q_A$.

The order of the gamma matrices in (\ref{eq:centralcharge}) matters, and is where the $B$-field enters. For a D2-brane, for instance, $\gamma_j \gamma_i = {1 \over 2} [\gamma_j, \gamma_i] + {1 \over 2} G_{ij}$. The first term is the central charge of the D2-brane itself, and the second is that of the $B_{ij} = {1 \over 2} G_{ij}$ D0-branes induced on it by the $B$-field. In general, expanding $Z(q)$ in antisymmetrized products of gamma matrices gives the gauge-invariant charges, which include the charges induced by the $B$-field. 

The thirty-two matrices (\ref{eq:centralcharge}) are linearly independent over the real numbers, so that every complex $4 \times 4$ matrix is $Z(q)$ for exactly one real $q$. In particular $D\, Z(q)$ is, and this defines $R_\rho\, q$ in the main text. The Dirac pairing is nonzero only between cycles of complementary dimension, e.g. D0 with D6 and D2 with D4, and for two complementary subsets $\langle w_A, w_{A'} \rangle = (-1)^{|A|/2}\, \epsilon_{A A'}$, where $\epsilon_{A A'}$ is the sign of the permutation that brings the indices of $A$ followed by those of $A'$ into the order $1, \dots, 6$. On integer charges the quartic invariant $I_4$ takes values in $4\mathbb{Z}$ and $4\mathbb{Z} + 3$, and it equals $-1$ for the bound state of a D0- and a D6-brane.

The rotations in the Weyl group of $E_6$, acting on the left-movers, are symmetries of the worldsheet theory, and multiply $Z(q)$ on the left by their lifts to spinors, of which there are $51840$. The orbit of the D0-brane under them consists of $25920$ branes and their anti-branes, all ${1 \over 2}$-BPS and of the mass of the D0-brane, and it contains the thirty-two basis charges. Six of the lifts commute with $D$, namely $\pm 1$ times the powers of the rotation of the plane of $z_3$ by $2\pi/3$, which is the product of the reflections in the roots $w_3$ and $w_4 + w_5$. There are therefore at least $8640$ distinct rotated lines. The line $\alpha$ is not among the six, since it maps $\rho$ to $\alpha^2 \rho$. The action of $\rho$ on a brane of the orbit is the image of the action of a rotated line on the D0-brane. More generally, for any ${1 \over 2}$-BPS D-brane of mass $M$, in units of $M_{\Dz}$, the matrix $Z/M$ is unitary, and has unit determinant because $I_4 = 0$. Its image under $\rho$ has $Z$ equal to $M D$ times this unitary matrix, with singular values $M d_\rho$, $M$, $M$, and $M d_\rho^{-1}$ and determinant $M^4$. It is therefore ${1 \over 8}$-BPS, with $I_4 = 27 M^4$.

\section{The charges of the Haagerup brane}
\label{sec:branecharges}

We next determine the phase $\nu$. The matrix $D$ depends on $\nu$, and so do the charges of the Haagerup brane. For definiteness we take the solution $\phi = \pi/2$ of (\ref{eq:tilt}), for which $x_2/y_1 = -i$. The other two solutions differ from it by a rotation of $\zeta_1$ by a cube root of unity. Expanding $D$ in products of the gamma matrices (\ref{eq:gammas}), one finds for instance that the integer D0-brane charge of $\rho \cdot \Dz$, that is, the coefficient of the D0-brane in its charge vector, is
\bea
\label{eq:Dzerocharge}
n_{\Dz} = {2 \over 3} \left( 1 + \mathrm{Im}\, \nu \right)~.
\eea
For a phase $\nu$ this is an integer only if $\mathrm{Im}\, \nu$ is $-1$ or ${1 \over 2}$, that is, only for $\nu = - i \omega^k$ with $k = 0, 1, 2$. For these three phases all thirty-two charges are integers, which gives (\ref{eq:phase}). Repeating the computation at a general point (\ref{eq:family}) of the two-sphere, we find no phase for which the charges are integers unless $\cos 2\theta = \pm 1/\sqrt{13}$ and $e^{3i\phi} = \pm i$. These points are the images of (\ref{eq:tilt}) under the symmetries of the lattice.

For $k = 0$, writing $[ij]$ and $[ijkl]$ for D2- and D4-branes wrapped on the corresponding cycles, the Haagerup brane has charges
\bea
\label{eq:rhoDzero}
\rho \cdot \Dz &=& - [12] - [13] + [14] - 2 [15] - [16] - [23] \no \\
&& +\, [24] - [26] - [35] - [45] - 2 [46] \no \\
&& -\, 2 [1235] - [1236] - [1245] \no \\
&& -\, 2 [1246] + [1256] - 2 [1345] \no \\
&& -\, 2 [1346] + [1456] - 2 [2345] \no \\
&& -\, 2 [2346] - 2 [2356] + [3456]~.
\eea
In the gauge-invariant charges the D2-brane charges cancel, the D4-brane charges are unchanged, and a D0-brane charge $q_0 = {3 \over 4}$ appears. This can be seen without computation; indeed, $D$ is Hermitian, while the contributions of D2- and D6-brane charges to $Z$ are anti-Hermitian, and the contribution of the D0-brane charge is one quarter of the trace of $D$, which is ${1 \over 4} (d_\rho - d_\rho^{-1})$. The D4-brane charges in (\ref{eq:rhoDzero}) are dual to the two-form $- {1 \over 2} P_{ij}\, w^i \wedge w^j$, with $w^i$ the basis dual to the $w_i$ and
\bea
\label{eq:Pmatrix}
P = \left( \begin{array}{cccccc} 0 & -1 & 0 & 2 & -2 & 2 \\ 1 & 0 & -1 & 0 & 2 & -2 \\ 0 & 1 & 0 & -1 & -2 & 1 \\ -2 & 0 & 1 & 0 & 1 & -2 \\ 2 & -2 & 2 & -1 & 0 & 0 \\ -2 & 2 & -1 & 2 & 0 & 0 \end{array} \right)~.
\eea
An integral antisymmetric form can be brought by an integral change of basis to a sum of terms $d_k\, dx^{2k-1} \wedge dx^{2k}$, with each $d_k$ dividing the next. For $P$ these integers are $1$, $1$, and $9$, which is (\ref{eq:Pcubed}). With respect to the complex structure $I$ of the coordinates $z_a$, with $z_a(Ix) = i\, z_a(x)$, the form $P$ is of type $(1,1)$, that is, $P(Ix, Iy) = P(x, y)$, and it is positive, that is, $P(x, Ix) > 0$ for all $x \neq 0$. This is the condition for $P$ to be the class of a holomorphic four-cycle $S$, where the torus is given the orientation defined by $I$, which is that of the ordered basis $w_i$. The D4-brane charge, being dual to $-P$, is thus that of a D4-brane wrapped on $S$ with the orientation opposite to the complex one. This is the orientation needed for a bound state with D0-branes. Indeed, on the supercharge $|{+}{+}{+}\rangle$, which the Haagerup brane preserves, the central charge of a D4-brane wrapped on a holomorphic four-cycle with its complex orientation is negative, while that of the D0-brane is positive. The Euler number of a smooth representative is $\chi(S) = \int P^3 = 54$.

To see the three D0-branes, recall that a D4-brane wrapped on $S$ carries a worldvolume flux $F$, and that its gauge-invariant charges depend on $F - B$. When $F = B$ the only induced charge is the D0-brane charge $-\chi(S)/24 = -{9 \over 4}$ due to the curvature of $S$ \cite{Minasian:1997mm}, with the sign appropriate to this orientation. The flux is quantized in such a way that $2F$ is congruent to $P$ modulo $2$ \cite{Freed:1999vc}. The choice $F = B$ is therefore allowed if $2B$ is congruent to $P$ modulo $2$, and indeed $G_{ij} - P_{ij}$ is even for all $i < j$ in (\ref{eq:gram}) and (\ref{eq:Pmatrix}). The gauge-invariant charges of the Haagerup brane, which are $-P$ and $q_0 = {3 \over 4}$, are thus those of this D4-brane together with ${3 \over 4} + {9 \over 4} = 3$ D0-branes. With $N$ D0-branes the charge would be $q_0 = N - {9 \over 4}$, and $I_4 = 4\, q_0 \cdot {1 \over 6} \int P^3 = 36 N - 81$, so that three is the smallest number for which $I_4$ is positive.

Two integer charge vectors with the same $I_4$ need not be related by a U-duality. The reason is the same as for the vectors $(1,0)$ and $(2,0)$, which are not related by $SL(2,\mathbb{Z})$ because the greatest common divisor of the components is invariant. For Type II strings on $T^6$ there are two further invariants of this kind \cite{Sen:2008sp}. To see this, note that from the charges one can form sets of integers, quadratic and quartic in $q$, on which U-duality acts by integer matrices, so that the greatest common divisor of each set is invariant. The quadratic set consists of the components of $q \otimes q$ in the adjoint representation of $E_{7(7)}$. For Ramond-Ramond charges these are the numbers ${1 \over 2} \langle q, \Sigma\, q \rangle$, with $\Sigma$ running over the generators of $\mathfrak{so}(6,6;\mathbb{Z})$, and for electric and magnetic charges $Q_e$ and $Q_m$ of the Neveu-Schwarz sector they are $Q_{e,i}\, Q_{m,j} - Q_{e,j}\, Q_{m,i}$, ${1 \over 2} Q_e^2$, ${1 \over 2} Q_m^2$, and $Q_e \cdot Q_m$. The quartic set consists of the numbers $q_a \tilde q_b - q_b \tilde q_a$, where $\tilde q$ is the charge vector, cubic in $q$, with $\langle q, \tilde q \rangle = 2 I_4$. For the Haagerup brane the two greatest common divisors are $1$ and $6$. 

The index formula of \cite{Sen:2008sp} applies when the first invariant is $1$ and the charges can be mapped by a U-duality to charges of the Neveu-Schwarz sector alone. To see that they can, first shift the $B$-field by an integral two-form to ${1 \over 2} P$, which is a T-duality. In the basis of (\ref{eq:Pcubed}) the integer charges then consist of D4-branes on the cycles $(3456)$, $(1256)$, and $(1234)$, D2-branes on $(56)$, $(34)$, and $(12)$, and D0-branes, so that every brane is wrapped on a union of the two-planes $(12)$, $(34)$, and $(56)$. Now apply a T-duality along the first circle, the S-duality of Type IIB, T-dualities along the first four circles, and the S-duality once more. This maps the D-branes wrapped on all eight unions of these two-planes to momenta and windings along the first two circles, NS5-branes, and Kaluza-Klein monopoles. For instance the D0-brane becomes in turn a D1-brane, a fundamental string, and a unit of momentum, all along the first circle. A last T-duality along the first circle returns to Type IIA. The index $d(q) = (-1)^{I_4} B_{14}$ is then $\sum_r r\, \hat c(I_4/r^2)$, where $r$ runs over the positive integers such that $2r$ divides the second invariant. Here $r$ is $1$ or $3$, and $\hat c(27) = 11552$ and $\hat c(3) = 8$ give $d(q) = 11576$, that is, $B_{14} = -11576$.

\section{Massless open strings and moduli}
\label{sec:massless}

We finally examine the open string spectrum on the Haagerup brane. The massless open strings between two branes are the chiral primaries of the $\cN=2$ algebra with $c=9$, which have weight $h = Q/2$ and $U(1)$ charge $Q = 0$, $1$, $2$, or $3$. A state with $Q = 0$ is the identity, and gives a vector multiplet. A state with $Q = 1$ gives a chiral multiplet. Reduced to the worldline, a vector multiplet contains three real scalars and a chiral multiplet one complex scalar, so that the nine transverse positions of the D0-brane fill its vector multiplet and its three chiral multiplets. The states with $Q = 2$ and $Q = 3$ are the conjugates of the chiral and vector multiplets of the strings with the opposite orientation.

In the $c=9$ theory, a state of the $c=8$ factor with weight $h$ and integer $U(1)$ charge $Q$ appears either as it stands, with the vacuum of the minimal model, or after spectral flow by one unit, with the primary of charge ${1 \over 3}$. Chiral primaries of charge one in the $c=9$ theory therefore arise from states with $(h, Q) = ({1 \over 2}, 1)$ and $(1, -2)$, those of charge two from $(1, 2)$ and $({1 \over 2}, -1)$, and those of charge zero and three from the vacuum. The module $M_{\pi_2}$ contains one state with $(h, Q) = ({1 \over 2}, 1)$ and one with $({1 \over 2}, -1)$, which in $F$ are the fermions $\psi_1$ and $\bar\psi_2$. The same holds for $M_{\sigma_1}$, where the states of the $\alpha$-twisted sector with $h = {1 \over 2}$ have charges $1$, ${1 \over 3}$, ${1 \over 3}$, $-{1 \over 3}$, $-{1 \over 3}$, and $-1$, and there are none with $h = 1$ and $Q = \pm 2$. The module $M_{\pi_1}$ contains one state with $(1, 2)$ and one with $(1, -2)$, which in $F$ are $\psi_1 \psi_2$ and its conjugate. The modules $M_{\sigma_{2,3}}$ and $M_{\mu_i}$ have no states of weight ${1 \over 2}$ or $1$. Each of $M_{\pi_1}$, $M_{\pi_2}$, and $M_{\sigma_1}$ thus contributes one chiral multiplet and one conjugate, and $V$ contributes one vector multiplet. With the multiplicities in (\ref{eq:annulus}) this gives three chiral multiplets between the two branes and twelve on the Haagerup brane, and for the D0-brane, whose open strings are (\ref{eq:decomp}), it gives three. The same counting applies to the images of these branes under $\alpha$. Between $\alpha^i \cdot \Dz$ and $\alpha^j \cdot \Dz$ with $i \neq j$ there is one chiral multiplet, since the $\alpha$-twisted sector contributes one. Between $\alpha^i \cdot \Dz$ and $\alpha^j \rho \cdot \Dz$ there are three for all $i$ and $j$, and between $\alpha^i \rho \cdot \Dz$ and $\alpha^j \rho \cdot \Dz$ with $i \neq j$ there are ten, because $\rho\, \alpha^k \rho = \alpha^{-k} + \rho + \alpha\rho + \alpha^2\rho$.

Finally we show that the Haagerup brane is moved by the translations of the torus and of its T-dual. The worldsheet theory of the torus has twelve conserved currents, the six left-moving currents $J^i$ and the six right-moving currents $\bar J^i$, which we take to be orthonormal. Translations of the torus are generated by one set of six combinations of them, and translations of the T-dual torus by the other. A combination $a \cdot J + b \cdot \bar J$ generates a symmetry of a brane only if no charge flows into the boundary of the worldsheet, i.e. only if the corresponding operator vanishes on the boundary. The two-point function of this boundary operator is proportional to $|a|^2 + |b|^2 - 2\, a^T g\, b$, where $g^{ij}$ is the coefficient of the two-point function of $J^i$ and $\bar J^j$ on the disk, divided by the disk partition function. For the D0-brane the boundary condition identifies the left- and right-moving currents, so that $g$ is an orthogonal matrix. Six combinations then vanish on the boundary, so the D0-brane is moved by the translations, and is invariant under the dual translations, as it should be for a brane with no Wilson lines. Fusing with $\rho$ acts on the left-moving currents by (\ref{eq:swap}), and multiplies the disk partition function by $d_\rho$. The matrix $g$ of the Haagerup brane therefore has singular values $d_\rho^{-1}$ of multiplicity four and $d_\rho^{-2}$ of multiplicity two. Both of them are smaller than one, so that the two-point function is positive for every nonzero $(a, b)$, and none of the twelve symmetries is preserved. The Haagerup brane thus belongs to a family with twelve real parameters, all of whose members preserve the same supercharges, because the translations commute with supersymmetry. The corresponding boundary operators are exactly marginal \cite{Drukker:2022pxk}, and they are the top components of six of the twelve chiral multiplets. Three of these are the positions of the D0-brane, carried along by the line. Indeed, the right-moving currents commute with $\rho$, and a translation of the D0-brane acts on it in the same way through the left- and the right-movers. The other three lie in the sectors twisted by $\rho$, $\alpha\rho$, and $\alpha^2\rho$.

\end{document}